\documentclass[aps,prb,10pt,superscriptaddress,amssymb,twocolumn,floatfix]{revtex4-2}
\usepackage{graphicx}
\usepackage{bm}
\usepackage{color}
\usepackage{braket}
\usepackage{standalone}
\usepackage{multirow}
\usepackage{tikz}
\usepackage{mathrsfs}
\usepackage{dsfont}
\usepackage{comment}
\usepackage{mathtools}
\usepackage{amsmath}
\usepackage{booktabs}
\usepackage[colorlinks,bookmarks = true,citecolor= blue,linkcolor=red,urlcolor=blue]{hyperref}
\usepackage[capitalise]{cleveref}
\usepackage{orcidlink}
\usepackage{xcolor}
\usepackage[dvipsnames]{xcolor}

\graphicspath{{./figures/}}
\begin{document}

\title{MacMahon necklaces meet Motzkin spin chains}

\author{Adishree Srinivasan}
\email{adishree22@iiserb.ac.in}
\affiliation{Department of Physics, Indian Institute of Science Education and Research, Bhopal, Madhya Pradesh 462066, India}
\affiliation{Institute of Mathematical Sciences, CIT Campus, Chennai 600113, India}

\author{Ritajit Kundu\orcidlink{0000-0003-4917-4020}}
\email{ritajitk@gmail.com}
\affiliation{Institute of Mathematical Sciences, CIT Campus, Chennai 600113, India}
\affiliation{Department of Physics, Indiana University, Bloomington, Indiana 47405, USA}
\affiliation{Quantum Science and Engineering Center, Indiana University, Bloomington, Indiana 47405, USA}

\author{Ajit C. Balram\orcidlink{0000-0002-8087-6015}}
\email{cb.ajit@gmail.com}
\affiliation{Institute of Mathematical Sciences, CIT Campus, Chennai 600113, India}
\affiliation{Homi Bhabha National Institute, Training School Complex, Anushaktinagar, Mumbai 400094, India}

\begin{abstract}
 Colored Motzkin chains are integer-spin systems with short-range interactions whose configurations can be represented as lattice paths composed of up, down, and flat steps. Under open boundary conditions, they possess a unique, highly entangled zero-energy ground state. Remarkably, periodic boundary conditions give rise to a highly degenerate zero-energy ground-state manifold. We show that a combinatorial structure known as MacMahon necklaces—equivalence classes of colored sequences under cyclic rotation—organizes a large family of these ground states. The local interactions allow steps to move and same-color up-down pairs to be removed, while preserving the cyclic order of unmatched colors. Consequently, cyclic rotations of the unmatched-color sequence identify configurations within the same ground-state class, mirroring the defining equivalence of a necklace under rotation. Each distinct necklace labels one up-type and one down-type ground state. Together with the balanced state and the two families of maximally unmatched all-up and all-down product states, this structure yields an exact count of the ground states and determines their distribution across conserved-charge sectors. We further construct the ground-state wavefunctions, determine their momenta, and numerically verify the predicted counting. Finally, we derive exact spin-wave excitations for necklaces with one flat step and show that, for chains with multiple colors, these excitations provide an upper bound on the global gap that decays as the inverse fourth power of the chain length. This connection suggests a broader strategy for uncovering hidden structures in quantum spin chains by mapping them to suitable combinatorial objects.
\end{abstract}

\maketitle

\section{Introduction}

Simple local rules can produce highly structured quantum ground states. A paradigmatic example is the Motzkin spin chain, whose ground state is built from lattice walks~\cite{Bravyi12}. Each site hosts a spin-$1$ degree of freedom, with three basis states representing an up-step, a down-step, or a flat step. For an open chain, the allowed Motzkin walks start and end at zero height and never pass below the horizontal axis. The equal-amplitude superposition of all such walks is the unique ground state of a local, frustration-free Hamiltonian~\cite{Bravyi12}. For integer spin $s>1$, each up- and down-step carries one of $s$ colors, with matched steps required to have the same color. This coloring enhances the entanglement entropy across the middle of the chain, changing its scaling from logarithmic for $s=1$ to proportional to the square root of the chain length for $s>1$~\cite{Movassagh16}. This square-root scaling is a striking departure from the entanglement behavior of typical one-dimensional systems: gapped ground states have bounded entanglement entropy~\cite{Hastings07}, while gapless ground states described by conformal field theory (CFT) exhibit logarithmic growth~\cite{CalabreseCardy_2004, CalabreseCardy_2009}.

Connecting the ends of the chain removes the boundary restrictions on the Motzkin paths and restores translation symmetry. On the resulting ring, paths may pass below zero height or end at a nonzero height. Consequently, the periodic chain has a highly degenerate zero-energy ground-state manifold. For the uncolored spin-$1$ chain of length $N$, local moves connect all configurations within each magnetization sector, yielding one ground state per sector and hence a $(2N+1)$-fold ground-state degeneracy~\cite{Pronko25_Motzkin,sengoku26}. Interestingly, the ground space of the periodic uncolored Motzkin chain also contains a subspace realizing an approximate quantum error-correcting code~\cite{Brandao19}. Periodic boundary conditions have also been studied for the colorless chain without the height-changing move, known as the free model, which reduces to an integrable model described by a periodic Temperley-Lieb algebra~\cite{Salberger_18}.

The ground-state structure of the periodic colored chain has remained largely unexplored. Unlike the uncolored chain, the colored model retains information in the colors of unmatched steps. We show that this information is naturally organized by MacMahon necklaces. Local moves shift steps and remove matched pairs while preserving the cyclic order of unmatched colors. The presence of a flat step also allows the unmatched-color sequence to rotate around the ring, so configurations related by cyclic rotation belong to the same connected class. Each distinct necklace thus labels one up-type and one down-type ground state. This structure yields an exact count of these ground states through MacMahon's formula~\cite{MacMahon91, Stanley15} and classifies them across conserved-charge sectors. Alongside these necklace states are the balanced state, an equal-amplitude superposition of all allowed configurations in which each color has equal numbers of up- and down-steps, and two families of all-up and all-down product states, with colors chosen independently at each site. Together, these states exhaust the ground-state manifold.

We construct normalized ground-state wavefunctions and determine their momentum quantum numbers. Exact diagonalization confirms the predicted ground-state counting for numerically accessible system sizes. For $s>1$, the ground-state degeneracy grows exponentially with chain length, with the two families of all-up and all-down product states providing the leading contribution and giving rise to a nonzero residual entropy density of $k_{\mathrm B}\ln(s)$. Finally, we derive exact spin-wave excitations for necklaces with a single flat step. For $s\geq2$, the lowest of these excitations occurs in mixed-color necklaces of maximal period $N-1$. Its gap is independent of $s$ and scales as $2\pi^2/N^4$ at large $N$. This provides an upper bound on the global gap that decays faster than the inverse-length scaling characteristic of a conventional CFT. Exact diagonalization reproduces the spin-wave gap and identifies it as the global-gap excitation for the largest sizes at which all charge sectors can be examined. The necklace construction also suggests a route to identifying analogous combinatorial structures in other spin chains, such as the Fredkin model~\cite{salberger16}.

The remainder of the article is organized as follows. Sec.~\ref{sec: model} reviews the open-boundary chain and establishes our notation. We introduce the Motzkin state and its parent Hamiltonian in Sec.~\ref{sub:Ground state and the parent Hamiltonian}, and discuss the symmetries of the Hamiltonian in Sec.~\ref{subsec:symm_open_H}. Sec.~\ref{sec: PBCs} introduces the periodic Hamiltonian and its zero-energy ground states. The ground-state degeneracy for a chain of length $N$ with $s$ colors is worked out in Sec.~\ref{sub:Ground-state degeneracy (GSD)}, and its counting formula is derived in Sec.~\ref{sub:Deriving the GSD formula}. We then resolve the ground states by their conserved charges in Sec.~\ref{subsec:ground_states_by_charge_sector} and present their wavefunctions and momentum quantum numbers in Sec.~\ref{sub:Ground-state wavefunctions and momentum quantum numbers}. We discuss the thermodynamic limit and residual entropy in
Sec.~\ref{sub:Thermodynamic limit and residual entropy}. Finally, we compare the predicted degeneracies with exact diagonalization on small systems in Sec.~\ref{sub:numerics}, and derive the exact spin-wave excitation in the one-flat-step sector along with the finite-size scaling of the gap in Sec.~\ref{sub:excitations}. Sec.~\ref{sec: Discussion} concludes with a summary of our findings and a discussion of open questions.

\section{Open Motzkin spin chains}
\label{sec: model}

\subsection{Ground state and the parent Hamiltonian}
\label{sub:Ground state and the parent Hamiltonian}
Before turning to the periodic colored Motzkin chain, we briefly review the open-boundary model and introduce our notation. Each site hosts a spin-$s$ degree of freedom with local basis $\left\{\ket{u^{(c)}},\ket{d^{(c)}}\right\}_{c=1}^{s} \cup\{\ket{f}\}$, 
where $\ket{u^{(c)}}$, $\ket{d^{(c)}}$, and $\ket{f}$ represent an up-step of color $c$, a down-step of color $c$, and a flat step, respectively. These steps correspond to displacements $(1,1)$, $(1,-1)$, and $(1,0)$ on the lattice.

\begin{figure*}[t]
    \centering
    \includegraphics[width=\textwidth]{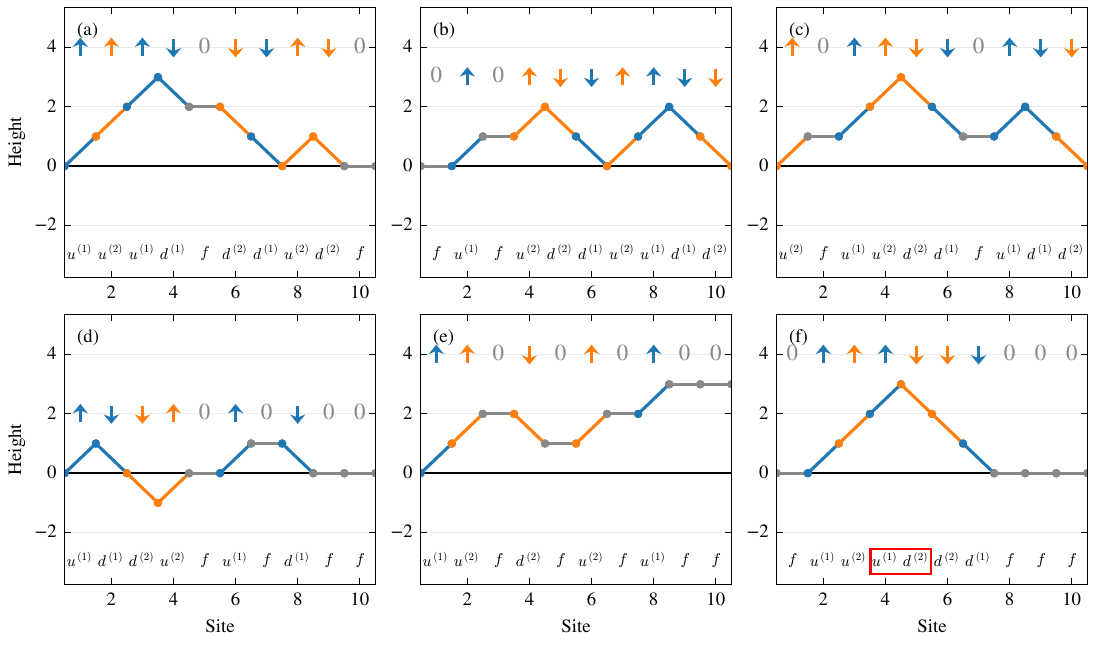}
    \caption{\textbf{Mapping spin configurations to lattice walks.} Six spin configurations and their corresponding lattice walks for $N=10$ and $s=2$. Up- and down-steps of colors $1$ and $2$ are denoted by blue and orange arrows, respectively, while gray symbols represent flat steps. Panels (a)--(c) show valid open-boundary Motzkin walks: they remain at nonnegative heights, return to zero, and have properly matched colors. Panels (d)--(f) show configurations that are invalid under open boundary conditions: (d) returns to zero but dips below the horizontal axis, (e) remains nonnegative but ends at nonzero height, and (f) contains a mismatched-color pair $u^{(1)}d^{(2)}$ (boxed) at sites $4$ and $5$. Under periodic boundary conditions, the boundary term is absent, so the constraints violated in (d) and (e) are lifted. However, the mismatched-color configuration in (f) remains excluded by the cross projector [Eq.~\eqref{eq: define_PI_cross}].}
    \label{fig:colored_motzkin_walk_examples}
\end{figure*}

A Motzkin walk of length $N$ starts at $(0,0)$, ends at $(N,0)$, and never passes below the horizontal axis. In an $s$-colored Motzkin walk, each up-step is matched to a subsequent down-step of the same color, following the usual nested-bracket matching rule. The unique open-boundary ground state is the normalized equal-weight superposition of all such walks. Figure~\ref{fig:colored_motzkin_walk_examples} illustrates the correspondence between spin configurations and lattice walks. Panels (a)--(c) show valid Motzkin walks, while panels (d)--(f) illustrate configurations that violate one or more of the open-boundary constraints.

We denote the normalized equal-weight superposition of all valid $s$-colored Motzkin paths of length $N$ by
\begin{equation}
    \ket{M_{N,s}} = \frac{1}{\sqrt{\mathcal{M}_{N,s}}}\sum_{\text{all $s$-colored walks}} \ket{m_{N, s}},
    \label{eq: open_hamiltonian_GS}
\end{equation}
where $m_{N, s}$ is an $s$-colored Motzkin path of length $N$, and $\mathcal{M}_{N,s}$ is the number of such paths.

To count these paths, let $k$ denote the number of matched up--down pairs. These $2k$ non-flat steps can occupy $\binom{N}{2k}$ sets of positions. Their relative ordering must form a Dyck path, giving $C_k$ possible arrangements, where $C_k$ is the $k$th Catalan number~\cite{Stanley15}. Each matched pair can independently carry one of $s$ colors, while the remaining $N-2k$ steps are flat. The total number of $s$-colored Motzkin walks is therefore
\cite{Movassagh16}
\begin{equation} 
\mathcal{M}_{N,s} =\sum_{k=0}^{\lfloor N/2\rfloor}\binom{N}{2k}C_k s^k, \qquad C_k=\frac{1}{k+1}\binom{2k}{k}. 
\end{equation}

These Motzkin states exhibit unusually high entanglement entropy. For large $N$ the state's half chain entanglement entropy is \cite{Movassagh16}
\begin{equation}
\label{eq: half_chain_EE_s_colored_Motzkin_chain}
    S=\sqrt{\frac{4\sqrt{s}}{2\pi\sqrt{s}+\pi}}\log_2(s)\sqrt{N}
     +\frac{1}{2}\log_2\left(N\right)+\mathcal O\left(1\right).
\end{equation}
Thus, for large $N$, the half-chain entanglement entropy scales as $\sqrt{N}$ for $s>1$, whereas for $s=1$ the color-dependent contribution vanishes and $S\sim (1/2)\log_2(N)$. For $s>1$, cutting the chain leaves a sequence of $h$ unmatched up-steps in one half whose colors must be matched in the other half. The height grows as $\sqrt N$ near the midpoint; thus the entropy grows as $\sqrt N$~\cite{Movassagh16}.

The state $\ket{M_{N,s}}$ is the unique zero-energy ground state of the frustration-free Hamiltonian~\cite{Bravyi12, Movassagh16}
\begin{equation}
    H=\sum_{j=1}^{N-1}
    \left(\Pi_{j,j+1}+\Pi^{\rm cross}_{j,j+1}\right)
    +\Pi^{\rm boundary}.
    \label{eq: Motzkin_Hamiltonian}
\end{equation}
The bulk term is a sum of local positive semidefinite operators,
\begin{equation}
\begin{aligned}
    \Pi_{j,j+1}=\sum_{c=1}^{s}\bigl(
    &\ket{U^{(c)}}_{j,j+1}\bra{U^{(c)}}_{j,j+1}
    +\ket{D^{(c)}}_{j,j+1}\bra{D^{(c)}}_{j,j+1}\\
    &+\ket{\psi_{\rm int}^{(c)}}_{j,j+1}
      \bra{\psi_{\rm int}^{(c)}}_{j,j+1}\bigr),
\end{aligned}
\label{eq: define_PI_j_jp1}
\end{equation}
where
\begin{align}
\ket{U^{(c)}}_{j,j+1}
    &=\frac{\ket{f_j,u_{j+1}^{(c)}}-
             \ket{u_j^{(c)},f_{j+1}}}{\sqrt{2}},\\
\ket{D^{(c)}}_{j,j+1}
    &=\frac{\ket{f_j,d_{j+1}^{(c)}}-
             \ket{d_j^{(c)},f_{j+1}}}{\sqrt{2}},\\
\ket{\psi_{\rm int}^{(c)}}_{j,j+1}
    &=\frac{\ket{f_j,f_{j+1}}-
             \ket{u_j^{(c)},d_{j+1}^{(c)}}}{\sqrt{2}}.
\end{align}
The first two terms generate hopping of colored up- and down-steps through flat sites. The third term generates pair creation and annihilation, $ff\leftrightarrow u^{(c)}d^{(c)}$. This pair-conversion process distinguishes the interacting Motzkin chain from its free variants \cite{Hao23, Tong21, Sugino_2018, Salberger_18}.

The boundary term in Eq.~\eqref{eq: Motzkin_Hamiltonian} is
\begin{equation}
    \Pi^{\rm boundary}
    =\sum_{c=1}^{s}\left(
      \ket{d^{(c)}}_1\bra{d^{(c)}}_1
      +\ket{u^{(c)}}_N\bra{u^{(c)}}_N
    \right),
    \label{eq: define_PI_boundary}
\end{equation}
which, together with the bulk terms, ensures that the paths in the open-chain ground state never go below the $x$-axis and return to zero height at the end. The boundary term selects the open-boundary Motzkin paths and, together with the open geometry, breaks translation invariance.

Finally, the cross term, 
\begin{equation}
    \Pi^{\rm cross}_{j,j+1}
    =\sum_{c_1\ne c_2}
      \ket{u^{(c_1)}d^{(c_2)}}_{j,j+1}
      \bra{u^{(c_1)}d^{(c_2)}}_{j,j+1}
    \label{eq: define_PI_cross}
\end{equation}
penalizes adjacent up- and down-steps of different colors, in combination with the bulk moves, to enforce properly nested color matching throughout each walk. For example, the sequence $u^{(1)}u^{(2)}d^{(2)}d^{(1)}$ is allowed in the walk, whereas $u^{(1)}u^{(2)}d^{(1)}d^{(2)}$ is excluded. Next, we discuss the symmetries of the Motzkin Hamiltonian of Eq.~\eqref{eq: Motzkin_Hamiltonian}.

\subsection{Symmetries}
\label{subsec:symm_open_H}
The open-boundary Motzkin Hamiltonian possesses several symmetries that organize its spectrum into distinct sectors~\cite{Menon2026symmetries}. For each color $c=1,\ldots,s$, define the charge
\begin{align}
    Q^{(c)}
    &=\sum_{j=1}^{N}
    \left(
    \ket{u^{(c)}}_j\bra{u^{(c)}}_j
    -\ket{d^{(c)}}_j\bra{d^{(c)}}_j
    \right) \\
    &=N_{u^{(c)}}-N_{d^{(c)}}. \nonumber
\end{align}
The charge $Q^{(c)}$ measures the net excess of up-steps over down-steps of color $c$. These mutually commuting charges also commute with $H$ and generate a $U(1)^s$ symmetry. Consequently, the Hamiltonian can be block-diagonalized according to the charge vector $\mathbf Q=(Q^{(1)},\ldots, Q^{(s)})$. Since every path in the unique open-boundary ground state contains matched up- and down-steps of each color, the ground state belongs to the $\mathbf Q=\mathbf 0$ sector.

Assigning spin projections $+c$, $0$ and $-c$ to the states $\ket{u^{(c)}}$, $\ket{f}$ and $\ket{d^{(c)}}$, respectively, the total magnetization is
\begin{equation}
    S_z^{\rm total}=\sum_{c=1}^{s}c\,Q^{(c)}.
\end{equation}
The conservation of magnetization readily follows from that of the individual color charges. For $s=1$, the magnetization and the only color-resolved charge, $Q^{(1)}$, are identical.

The Hamiltonian is also invariant under global permutations of the color labels. A permutation $g\in S_s$ acts simultaneously at every site as $u^{(c)}\mapsto u^{(g(c))}$ and $d^{(c)}\mapsto d^{(g(c))}$. This symmetry maps a charge sector to one with permuted charge components, ensuring that the corresponding sectors have identical spectra. Another symmetry combines spatial reflection with interchange of up- and down-steps of each color, $u^{(c)}\leftrightarrow d^{(c)}$. This transformation maps $\mathbf Q\mapsto-\mathbf Q$, so sectors related by charge inversion also have identical spectra. Finally, the Hamiltonian has real matrix elements in the computational basis. Complex conjugation therefore preserves each charge sector, allowing an eigenbasis of each block to be chosen real. Next, we introduce the periodic Motzkin spin chains that are the main focus of this work.

\section{Periodic Motzkin spin chains}
\label{sec: PBCs}
To impose periodic boundary conditions, we remove the boundary projectors and apply the same local interactions across the bond joining sites $N$ and $1$. The resulting Hamiltonian is
\begin{equation}
\label{eq: Motzkin_Hamiltonian_PBCs}
    H_{\rm PBC}
    =\sum_{j=1}^{N}
    \left(\Pi_{j,j+1}+\Pi^{\rm cross}_{j,j+1}\right),
    \qquad N+1\equiv1.
\end{equation}

The color charges $\mathbf Q=(Q^{(1)},\ldots,Q^{(s)})$ introduced in Sec.~\ref{subsec:symm_open_H} remain conserved. In addition, $H_{\rm PBC}$ commutes with translation by one site. Because translation also commutes with every $Q^{(c)}$, eigenstates can be labeled by both their charge vector and crystal momentum $k=2\pi q/N$, with $q=0,\ldots, N-1$.

Without the boundary restrictions, walks appearing in periodic ground states may pass below the horizontal axis or end at nonzero height as shown in \cref{fig:colored_motzkin_walk_examples}. The uncolored periodic chain ($s=1$) was studied in Ref.~\cite{Brandao19}, which showed that it contains a subspace that realizes an approximate quantum error-correcting code. Ref.~\cite{Pronko25_Motzkin} studied the chain further and conjectured that, for a chain of length $N$, its zero-energy ground state degeneracy is $2N+1$. This conjecture was proved in Ref.~\cite{sengoku26} by determining the connected classes generated by its local moves. Here, we extend the analysis to colored chains with $s>1$.

\subsection{Ground state degeneracy}
\label{sub:Ground-state degeneracy (GSD)}
For a periodic chain of $N$ sites with $s$ colors, let $\mathcal D_{N,s}$ denote the zero-energy
ground-space dimension of the Hamiltonian of Eq.~\eqref{eq: Motzkin_Hamiltonian_PBCs}. The main result of this work is
\begin{equation}
    \mathcal D_{N,s}
    =1+2\sum_{m=1}^{N-1}\mathcal N(m,s)+2s^N.
    \label{eq: colored_PBC_Motzkin_GSD}
\end{equation}
The three terms count, respectively, the fully balanced state, which is the equal-weight superposition of configurations in which each color has equal numbers of up- and down-steps; the classes with \(1\le m<N\) unmatched steps, which we call necklace states; and the states with
\(N\) unmatched steps, which we call all-up and all-down or maximally unmatched states. The quantity $\mathcal N(m,s)$ counts necklaces with $m$ beads, each of which could be one of $s$ colors. Colored sequences that differ only by a cyclic rotation count as the same necklace. MacMahon's formula counts the number of distinct necklaces as~\cite{Moreau72, Jablonski92, MacMahon91, Flajolet_Sedgewick_2009, Stanley15}
\begin{equation}
    \mathcal N(m,s)
    =\frac{1}{m}\sum_{d\mid m}\phi(d)s^{m/d},
    \label{eq:Necklace_formula}
\end{equation}
where $\phi$ is Euler's totient function. The sum runs over the positive divisors of $m$.

As a check, for $s=1$ there is one necklace at every $m$: $\mathcal N(m,1)=1$. Equation~\eqref{eq: colored_PBC_Motzkin_GSD} then gives $ \mathcal D_{N,1}=1+2(N-1)+2=2N+1$, with one ground state in each charge sector $Q=-N,-N+1,\ldots,N$, as established for the periodic spin-1 Motzkin
chain~\cite{Pronko25_Motzkin,sengoku26}.

\subsection{Deriving the ground state degeneracy formula}
\label{sub:Deriving the GSD formula}
The derivation of the ground-state degeneracy (GSD) relies on the relation between local moves and zero-energy states. For a frustration-free Hamiltonian whose local terms equate the amplitudes of basis configurations related by reversible moves, the zero-energy states are organized into connected classes, or orbits, of these moves~\cite{salberger16}. Within each allowed class, all configurations have equal amplitudes, so each class contributes one ground state. However, if a class contains a configuration penalized by the cross projector, its ground-state amplitude must vanish throughout the entire class. Thus, counting the ground states reduces to counting the allowed connected classes. This idea was used in Ref.~\cite{sengoku26} to show that each fixed-magnetization sector of the periodic spin-$1$ Motzkin chain forms a single connected class, thereby proving its $(2N+1)$-fold ground-state degeneracy.

For the colored chain, the projectors in
Eq.~\eqref{eq: define_PI_j_jp1} relate configurations through
the following reversible moves on neighboring sites:
\begin{subequations}\label{eq:Motzkin_PBC_local_moves}
\begin{align}
  g_{U}^{(c)}(i)&:\quad u^{(c)}_i f_{i+1} \leftrightarrow f_i u^{(c)}_{i+1}, \label{eq:gU}\\
  g_{D}^{(c)}(i)&:\quad d^{(c)}_i f_{i+1} \leftrightarrow f_i d^{(c)}_{i+1}, \label{eq:gD}\\
  g_{\psi}^{(c)}(i)&:\quad u^{(c)}_i d^{(c)}_{i+1} \leftrightarrow f_i f_{i+1}. \label{eq:gpsi}
\end{align}
\end{subequations}
where $i=1,\ldots,N$ with the identification that $N+1\equiv1$. The first two moves pass a colored step through a flat step. The third replaces an ordered, same-color up--down pair by two flat steps, or reverses this replacement; it does not act on $d^{(c)}_i u^{(c)}_{i+1}$. The cross projector requires any configuration containing $u^{(c_1)}_i d^{(c_2)}_{i+1}$ with $c_1\ne c_2$ to have zero
ground-state amplitude. For ease of notation, when writing a complete configuration as a string, we suppress the site indices: the $j$th symbol in the string refers to site $j$. The last and first symbols are adjacent across the periodic bond $(N,1)$.

The charge sectors that contribute to the zero-energy ground-state manifold obey either $Q^{(c)} \geq 0$ or $Q^{(c)} \leq 0$ for all components of $\bm Q$. We refer to these as up-type and down-type sectors, respectively. A mixture of positive and negative charges would require mismatched up- and down-steps of different colors to coexist. Such a configuration cannot have zero energy due to the cross-projector in the periodic Hamiltonian. The two sign choices are related by the combined spin-flip and reflection symmetry described in Sec.~\ref{subsec:symm_open_H}.

\begin{figure*}
    \centering
    \includegraphics[width=\textwidth]{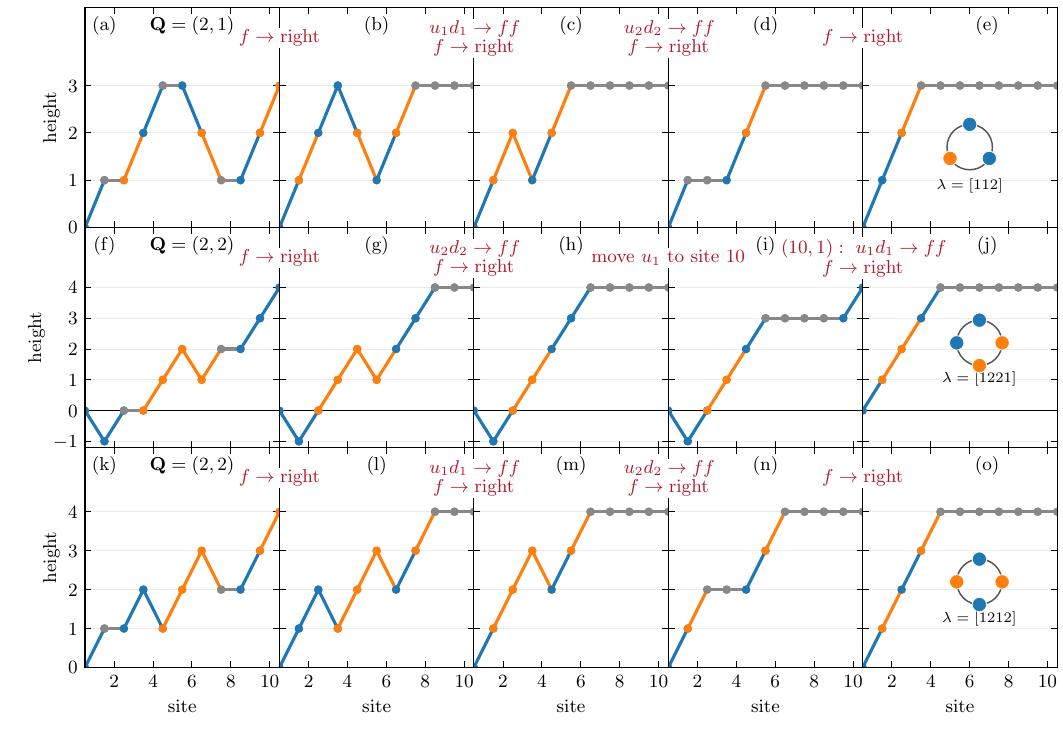}
    \caption{\textbf{Reduction to necklace states for $N=10$ and $s=2$.}
Blue and orange arrows indicate up- and down-steps of colors 1 and 2, respectively; gray arrows indicate flat steps. In each row, the local moves shown between panels reduce the leftmost configuration---(a), (f), or (k)---to the rightmost one---(e), (j), or (o). The colors of the surviving up-steps form the necklaces shown in the rightmost panels. Configurations (f) and (k) have the same charge vector, $\bm Q=(2,2)$, but reduce to different necklaces, $[1212]$ and $[1221]=[1122]$, so they belong to distinct connected classes.}
    \label{fig:necklace_reduction_N10}
\end{figure*}
Having identified the charge sectors that can support ground states, we now count the connected classes within them. We extend the reduction procedure of Ref.~\cite{sengoku26} to find a reduced representative for each class; a mismatched-color pair instead identifies a class that does not contribute to the ground state. We proceed as follows:
\begin{enumerate}
    \item Use $g_U^{(c)}$ and $g_D^{(c)}$ to move the flat steps to the right, obtaining $wf^{N-|w|}$, where $w$ is the ordered sequence of non-flat steps with length $|w|$.

    \item Look for adjacent ordered pairs $u^{(c)}d^{(c')}$ in $w$. If $c=c'$, replace the pair by $ff$ using $g_{\psi}^{(c)}$, move the resulting flat steps to the right, and repeat until no such pairs remain. If $c\ne c'$, the cross projector excludes the entire connected class from the ground-state space.

    \item When no such pair remains within $w$, all the remaining down-steps must precede the up-steps:
    \[
        w=d^{(a_1)}\cdots d^{(a_\mu)}
          u^{(b_1)}\cdots u^{(b_\nu)},
    \]
     where $\mu \geq 0$ and $\nu \geq 0$ are the numbers of remaining down-steps and up-steps. The color labels $a_i$ and $b_i$ retain their order, since the moves do not sort steps by color.

    \item If $\mu,\nu>0$, move the intervening flat steps aside so that
    the last up-step and first down-step meet across the periodic
    bond. A same-color pair can be removed with $g_{\psi}^{(c)}$; a
    different-color pair excludes the class. Repeat until only
    up-steps or only down-steps remain.
\end{enumerate}

Thus every class that contributes a ground state has a reduced
representative of the form
\begin{equation}
\label{eq: reduced_form}
    u^{(c_1)}\cdots u^{(c_m)}f^{N-m}
    \quad\text{or}\quad
    d^{(c_1)}\cdots d^{(c_m)}f^{N-m}.
\end{equation}

Here, $m=\sum_{c=1}^{s}|Q^{(c)}|$ is the number of unmatched colored steps; when $m=0$, both forms given in Eq.~\eqref{eq: reduced_form} reduce to $f^N$. The color sequence $(c_1,\ldots,c_m)$ retains its relative order under the local moves. For $m<N$, cyclic rotations of this sequence label the same connected class.

Within each allowed charge sector $\bm Q$, we label connected classes
by $\lambda$, where
\begin{equation}
    \lambda=\begin{cases}
        \varnothing, & m=0,\\
        [c_1\cdots c_m], & 1\leq m<N,\\
        (c_1,\ldots,c_N), & m=N.
    \end{cases}
    \label{eq:class_label_convention}
\end{equation}
Each pair $(\bm Q,\lambda)$ specifies a connected class $\mathcal C_{\bm Q,\lambda}$. Here $\varnothing$ denotes the empty color sequence of the representative $f^N$, not an empty class. For $1\leq m<N$, square brackets identify cyclic rotations, such as
$[112]\equiv[121]\equiv[211]$, but not arbitrary rearrangements: $[1212]\ne[1122]$, even though both sequences contain two steps of each color. \cref{fig:necklace_reduction_N10} illustrates reductions to the labels $[112]$, $[1221]$, and $[1122]$; the latter two label distinct classes in the same charge sector. At $m=N$, parentheses preserve site order: $(112)$ and $(121)$ label distinct classes when $N=3$. Interleaving commas are omitted when colors have single-digit labels, so $(112)\equiv(1,1,2)$.

We illustrate the reduction process for a chain with $s=2$ and $N=6$, writing $u_c\equiv u^{(c)}$ and $d_c\equiv d^{(c)}$. The configuration $d_1u_2u_1d_1fu_1$ in the charge sector $(Q^{(1)},Q^{(2)})=(0,1)$ reduces as
\begin{align}
d_1u_2u_1d_1fu_1
&\xrightarrow{g_{\psi}^{(1)}(3)} d_1u_2f^3u_1 \nonumber\\
d_1u_2f^3u_1 &\xrightarrow{g_{\psi}^{(1)}(6)} fu_2f^4 \nonumber\\
fu_2f^4&\xrightarrow{g_{U}^{(2)}(1)} u_2f^5 .
\end{align}
The first move removes the matched pair on sites $(3,4)$ and replaces it with two flat steps. The second move removes $u_1d_1$ across the periodic bond $(6,1)$, replacing it with two flat steps. The final move slides the remaining up-step to the left of the flat one, resulting in the reduced configuration that belongs to the class $\lambda=[2]$.

Now consider $d_2u_1f^4$, which has charges $(1,-1)$. Moving $u_1$
through the four flat steps gives
\begin{equation}
    d_2u_1f^4
    \xrightarrow{g_{U}^{(1)}(2),\,\ldots,\,g_{U}^{(1)}(5)}
    d_2f^4u_1.
\end{equation}
Sites $N$ and $1$ now form the mismatched-color pair $u_1d_2$. The cross projector forces its ground-state amplitude to vanish. As the moves equate amplitudes, the entire connected class does not contribute to the ground state. More generally, for any charge sector containing both $Q^{(c_1)} > 0 , Q^{(c_2)}< 0$ for distinct colors $c_1 \ne c_2$, there are no zero-energy ground states. We now count the classes contributing to Eq.~\eqref{eq: colored_PBC_Motzkin_GSD}.

\subsubsection{The fully balanced sector \texorpdfstring{$(m=0)$}{(m=0)}}

The fully balanced ground state lies in the charge sector $\bm Q=\bm 0$. It is the equal-amplitude sum of configurations in which the up- and down-steps have properly matched colors. These include the usual colored Motzkin paths and closed paths that dip below the $x$-axis. Configurations with mismatched colors have zero ground-state amplitude because their connected class contains a pair penalized by the cross projector.

Using $g_U^{(c)}$ and $g_D^{(c)}$ to move flat steps exposes same-color up--down pairs, including across the periodic bond. Repeated applications of $g_\psi^{(c)}$ reduce every allowed configuration to $f^N$. The allowed configurations therefore form one connected class and contribute a single ground state, the first term in \cref{eq: colored_PBC_Motzkin_GSD}.

\subsubsection{Necklace states
\texorpdfstring{$(1\le m\le N-1)$}{(1 <= m <= N-1)}}

For $1\le m<N$, each allowed class reduces to $v f^{N-m}$, where $v$ is an ordered sequence of $m$ unmatched steps pointing in the same direction. The remaining flat step allows local moves to rotate the color sequence around the periodic chain, while preserving its cyclic order. Thus, two reduced configurations belong to the same class exactly when their color sequences differ by a cyclic rotation. Classifying the connected classes is therefore precisely the necklace problem, which counts the number of ordered sequences of $m$ beads up to rotations, with $s$ possible colors for each bead.

A rotation by $r$ positions leaves invariant $s^{\gcd(m,r)}$ color sequences. Using the Cauchy–Frobenius–Burnside lemma, we get MacMahon's necklace formula \cite{MacMahon91, Flajolet_Sedgewick_2009}
\begin{equation}
    \mathcal N(m,s)
    =\frac{1}{m}\sum_{r=0}^{m-1}s^{\gcd(m,r)}
    =\frac{1}{m}\sum_{d\mid m}\phi(d)s^{m/d},
\end{equation}
where $\phi$ is Euler's totient function. Each necklace labels
one up-type and one down-type class. Hence these sectors contribute
$2\mathcal N(m,s)$ ground states at fixed $m$, giving the second
term in \cref{eq: colored_PBC_Motzkin_GSD}.

\subsubsection{The maximally unmatched states
\texorpdfstring{$(m=N)$}{(m=N)}}

When $m=N$, the classification above leaves only configurations consisting entirely of up-steps or entirely of down-steps. These configurations are frozen under the local moves in \cref{eq:Motzkin_PBC_local_moves}, so each ordered coloring forms its own zero-energy class and can be viewed as a necklace with a fixed origin, i.e., a distinguished starting site. There are $s^N$ all-up colorings and $s^N$ all-down colorings, giving the final contribution $2s^N$ in \cref{eq: colored_PBC_Motzkin_GSD}.

\subsection{Ground state degeneracy by charge sectors}
\label{subsec:ground_states_by_charge_sector}
The preceding classification counts ground states across all charge sectors. We now resolve the count by the charge vector $\bm Q$. For $m>0$, a contributing charge vector is either up-type, with
$Q^{(c)}\geq 0$ for every color and $\sum_c Q^{(c)}=m$, or down-type, with \(Q^{(c)}\leq0\) for every color and \(\sum_c|Q^{(c)}|=m\). The number of ways of distributing the $m$ unmatched steps among $s$ colors is equivalent to the number of ways to place \(m\) indistinguishable balls into \(s\) distinguishable bins. This is solved by placing $s-1$ bars among the $m$ balls to divide them into $s$ bins, which results in $\binom{m+s-1}{s-1}$ ways. Thus, there are $\binom{m+s-1}{s-1}$ up-type charge vectors and the same number of down-type vectors.  Let \(\mathcal R_m\) denote the set of charge vectors whose sectors contain ground states with \(m\) unmatched steps. Then
\begin{equation}
    |\mathcal R_m|
    =2\binom{m+s-1}{s-1},
    \qquad 1\leq m\leq N.
    \label{eq:Q_count_for_fixed_m}
\end{equation}
At $m=0$, only the balanced sector $\bm Q=\bm 0$ contributes: $|\mathcal R_0|=1$ and $\mathcal D_{N,s}(\bm 0)=1$. For $s=1$, every contributing charge sector contains exactly one ground state. For $s>1$, a sector can contain several ground states, so $|\mathcal R_m|$ does not generally give the ground-state count.

To count ground states in one contributing sector, note that $\sum_{c=1}^s |Q^{(c)}|=m$. When $1\leq m<N$, the charge vector fixes the number of unmatched steps of each color. Their cyclic order can still vary, and distinct necklaces give distinct ground states. P\'olya's enumeration theorem gives the number of necklaces with this fixed color content as \cite{MacMahon91, Polya37, Gilbert61, Sawada23}:
\begin{align}
    &\mathcal D_{N,s}(\mathbf Q) \nonumber \\
    &=\frac{1}{m}
    \sum_{d\mid g(\mathbf Q)}
    \phi(d)\,
    \frac{(m/d)!}{\prod_{c=1}^{s}(|{Q^{(c)}}|/d)!},
    \quad 1\leq m<N.
    \label{eq:necklace_Q_resolved_GSD}
\end{align}
Here $g(\mathbf Q)=\gcd(|Q^{(1)}|,|Q^{(2)}|,\cdots,|Q^{(s)}|)$ is the greatest common divisor of the charge magnitudes. The sum over $d$ in Eq.~\eqref{eq:necklace_Q_resolved_GSD} is over the positive divisors of $g(\mathbf Q)$.

When $m=N$, no flat step remains, and each ordering of the colors is
an isolated ground state. The number in a fixed up- or down-type
charge sector is therefore
\begin{equation}
     \label{eq:unbalanced_Q_resolved_GSD}
    \mathcal D_{N,s}(\mathbf Q)
    =\frac{N!}{\prod_{c=1}^{s}|Q^{(c)}|!},
    \qquad m=N.
\end{equation}
For $1\leq m<N$, summing over up-type charge vectors counts every $s$-color necklace of length $m$ exactly once; the down-type sectors give the same count. At $m=N$, summing over color multiplicities gives $s^N$ all-up states and $s^N$ all-down states. Together with the balanced state, these recover \cref{eq: colored_PBC_Motzkin_GSD}. Next, we discuss the ground state wave functions and their momentum quantum numbers.

\subsection{Ground-state wavefunctions and momentum quantum numbers}
\label{sub:Ground-state wavefunctions and momentum quantum numbers}

We use the class labels $\lambda$ defined in \cref{eq:class_label_convention}. Let $p(\lambda)$ be the number of distinct cyclic rotations of the color sequence encoded by $\lambda$,
with $p(\varnothing)=1$ by convention. The size of a class determines the normalization of its ground state. In an up-type sector, a configuration with $r$ matched up--down pairs
has $m+r$ up-steps, $r$ down-steps, and $N-m-2r$ flat steps. Its uncolored step sequence fixes the matching of the pairs. The pairs have $s^r$ possible colorings, while the unmatched steps have $p(\lambda)$ distinct color sequences. Consequently,
\begin{equation}
\begin{aligned}
|\mathcal C_{\bm Q,\lambda}|
&=p(\lambda)
\sum_{r=0}^{\lfloor(N-m)/2\rfloor}
\binom{N}{m+2r}\binom{m+2r}{r}s^r,
\end{aligned}
\label{eq:necklace_class_size}
\end{equation}
where $0\leq m<N$.
The same result holds in a down-type sector after exchanging up- and
down-steps. In particular, the balanced class has size
\begin{equation}
|\mathcal C_{\bm 0,\varnothing}|
=\sum_{r=0}^{\lfloor N/2\rfloor}
\binom{N}{2r}\binom{2r}{r}s^r.
\end{equation}

By the orbit theorem of Ref.~\cite{salberger16},
together with the cross-projector constraint, each allowed class
supports one equal-amplitude ground state. For $0\leq m<N$, its
normalized state is
\begin{equation}
\ket{\bm Q,\lambda}
=\frac{1}{\sqrt{|\mathcal C_{\bm Q,\lambda}|}}
\sum_{w\in\mathcal C_{\bm Q,\lambda}}\ket{w}.
\end{equation}
This includes the balanced state $\ket{\bm 0,\varnothing}$.

For $m=N$, the label $\lambda=(c_1,\ldots,c_N)$ specifies an ordered
color sequence, with color $c$ appearing $|Q^{(c)}|$ times. Each
allowed class is a singleton, so its ground state is
\begin{equation}
\ket{\bm Q,\lambda}
=
\begin{cases}
\ket{u^{(c_1)}\cdots u^{(c_N)}}, & \text{up-type},\\
\ket{d^{(c_1)}\cdots d^{(c_N)}}, & \text{down-type}.
\end{cases}
\end{equation}
Ground states belonging to distinct classes are orthogonal because
their sets of basis configurations are disjoint, i.e., 
$
\braket{\bm Q',\lambda'|\bm Q,\lambda}
=\delta_{\bm Q',\bm Q}\,\delta_{\lambda',\lambda}.
$

Let $T$ translate the chain by one site, and define momentum through
$T\ket{\psi_k}=e^{ik}\ket{\psi_k}$. For $m<N$, translation preserves
each allowed class and merely permutes the terms in its equal-amplitude
ground state. Hence every balanced or necklace state has momentum
$k=0$.

For $m=N$, translation may carry a product ground state into a
different singleton class with the same charge vector. Choose one
representative $\lambda$ from each translation orbit of these classes,
and let $p=p(\lambda)$ be the smallest positive integer such that
$T^p\ket{\bm Q,\lambda}=\ket{\bm Q,\lambda}$. The $p$ translated product
states are distinct and orthogonal. Their Fourier combinations are
\begin{align}
\ket{\bm Q,\lambda;k}
&=\frac{1}{\sqrt p}\sum_{r=0}^{p-1}
e^{-\iota kr}T^r\ket{\bm Q,\lambda},
\\
k&=\frac{2\pi\ell}{p},
\qquad \ell=0,\ldots,p-1. \nonumber
\end{align}
These normalized ground states satisfy
$T\ket{\bm Q,\lambda;k}=e^{ik}\ket{\bm Q,\lambda;k}$.
Since $p$ divides $N$, their momenta belong to the allowed set
$k_q=2\pi q/N$, with $q=0,\ldots,N-1$.

For $m=N$, let $\mathcal D_{N,s}(k_q)$ denote the number of all-up type maximally unmatched ground states with momentum $k_q=2\pi q/N$. We obtain this count by evaluating the trace of $T^r$ over the $m=N$ ground-state subspace in two bases. In the product-state basis, the trace counts the all-up colorings fixed by a shift of $r$ sites, which is given by $s^{\gcd(N,r)}$. In the momentum basis, each state with momentum $k_q$ contributes a phase $e^{ik_q r}$. Equating the two traces gives $s^{\gcd(N,r)}=\sum_{q=0}^{N-1} e^{ik_q r}\mathcal D_{N,s}(k_q)$. Applying the inverse discrete Fourier transform and grouping the shifts by $n=N/\gcd(N,r)$ gives
\begin{align}
    \mathcal D_{N,s}(k_q)
    &= \frac{2}{N}\sum_{r=0}^{N-1}
       e^{-ik_q r}s^{\gcd(N,r)}, \quad m=N \nonumber\\
    &= \frac{2}{N}\sum_{n\mid N}s^{N/n}c_n(q),
\end{align}
where $c_n(q)=\sum_{\substack{0\leq a<n\\\gcd(a,n)=1}} e^{-2\pi iq a/n}$ is the Ramanujan sum. The shifts in each group are $r=(N/n)a$, so their Fourier phases sum to $c_n(q)$. The same argument gives $\mathcal D_{N,s}(k_q)$ all-down ground states at each momentum $k_q$.

\subsection{Thermodynamic limit and residual entropy}
\label{sub:Thermodynamic limit and residual entropy}

For fixed \(s>1\), the \(d=1\) term in MacMahon's necklace formula
gives~\cite{Flajolet_Sedgewick_2009}
\begin{equation}
    \mathcal N(m,s)
    =\frac{s^m}{m}
     +\mathcal O\left(\frac{s^{m/2}}{m}\right)
    \qquad (m\to\infty).
\end{equation}
The dominant contribution to the necklace sum comes from $m$ close to $N$. Writing \(j=N-m\), we obtain
\begin{align}
    \sum_{m=1}^{N-1}\mathcal N(m,s)
    &=\frac{s^N}{N}
      \sum_{j=1}^{N-1}\frac{s^{-j}}{1-j/N}
      +\mathcal O(s^{N/2}) \nonumber\\
    &=\frac{s^N}{(s-1)N}
      +\mathcal O\left(\frac{s^N}{N^2}\right).
\end{align}
Substituting this result into
\cref{eq: colored_PBC_Motzkin_GSD} gives
\begin{equation}
    \mathcal D_{N,s}
    =2s^N\left[
        1+\frac{1}{(s-1)N}
        +\mathcal O\left(\frac{1}{N^2}\right)
      \right],
    \qquad s>1.
    \label{eq:GSD_asymptotic}
\end{equation}
Thus, in the thermodynamic limit the maximally unmatched states dominate the ground space. The number of necklace states is smaller by a factor of order \(N\).

The residual entropy, i.e., the zero-temperature Boltzmann entropy associated with the full
ground-state manifold is
\begin{equation}
    S_0(N,s)
    =k_{\mathrm B}\ln\mathcal D_{N,s}.
\end{equation}
For \(s>1\), \cref{eq:GSD_asymptotic} yields
\begin{equation}
    S_0(N,s)
    =k_{\mathrm B}\left[
        N\ln s+\ln 2
        +\frac{1}{(s-1)N}
        +\mathcal O\left(\frac{1}{N^2}\right)
      \right].
\end{equation}
For \(s=1\), the exact result is
\(S_0(N,1)=k_{\mathrm B}\ln(2N+1)\).

Define the finite-size entropy per site or the entropy density as \(s_0(N,s)=S_0(N,s)/N\). Its thermodynamic limit is
\begin{equation}
    \lim_{N\to\infty}s_0(N,s)
    =\begin{cases}
        k_{\mathrm B}\ln s, & s>1,\\
        0, & s=1.
      \end{cases}
\end{equation}
Thus the periodic colored chain has a nonzero residual entropy density for $s>1$. In the uncolored chain, the residual entropy grows only logarithmically with $N$, and the residual entropy density vanishes for it.

\begin{figure*}[t]
    \centering
    \includegraphics[width=\linewidth]{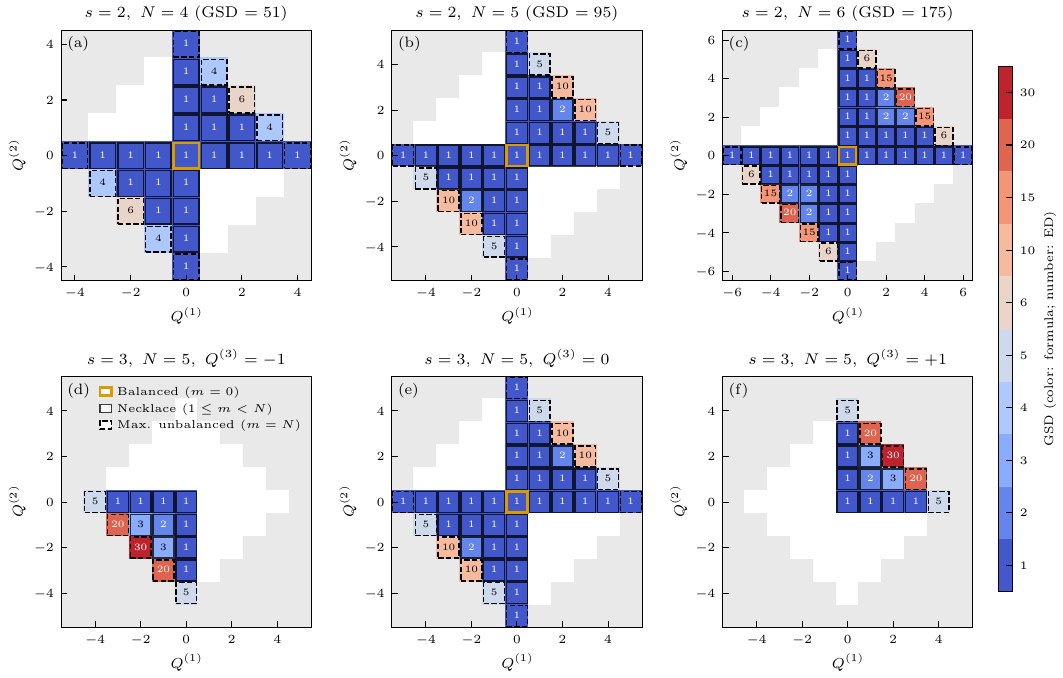}
    \caption{\textbf{Charge-resolved ground-state degeneracy of periodic colored Motzkin chains.} Panels (a)--(c) show the $(Q^{(1)},Q^{(2)})$ sectors for $s=2$ at $N=4,5,6$; panels (d)--(f) show the $Q^{(3)}=-1,0,+1$ slices for $s=3$ at $N=5$. Cell colors give the predicted degeneracies, and the numbers give independent exact-diagonalization counts. They agree in every displayed sector. Orange solid, black solid, and black dashed outlines identify balanced, necklace, and maximally unmatched sectors, respectively. White cells are charge sectors with no zero-energy state; gray cells lie outside the allowed charge range.}
    \label{fig:verification_of_GSD}
\end{figure*}
\subsection{Testing the ground state degeneracy formula against exact diagonalization}
\label{sub:numerics}

We use exact diagonalization (ED) of $H_{\mathrm{PBC}}$ in \cref{eq: Motzkin_Hamiltonian_PBCs} to check the charge-resolved ground-state counts. We diagonalize the Hamiltonian separately in each charge sector and count eigenvalues satisfying $|E|<10^{-9}$ as numerical zeros.

For $s=2$, \cref{fig:verification_of_GSD}(a)--(c) compares results of ED with the counting formulae at $N=4,5,6$. Panels (d)--(f) of \cref{fig:verification_of_GSD} show the $Q^{(3)}=-1,0,1$ slices for $s=3$ and $N=5$. The cell colors encode the predicted degeneracies, while the numbers give the independently computed ED counts. They agree across all computed charge sectors. Zero modes occur only when the nonzero components of $\bm Q$ have the same sign, or when $\bm Q=\bm 0$. The latter sector contributes one balanced state; sectors with $1\leq m<N$ have the fixed-content necklace counts in \cref{eq:necklace_Q_resolved_GSD}; and the $m=N$ sectors have the multinomial counts in \cref{eq:unbalanced_Q_resolved_GSD}. Orange solid, black solid, and black dashed outlines mark these three types of sector, respectively. Summing the ED counts over all sectors reproduces \cref{eq: colored_PBC_Motzkin_GSD}: the totals are $51$, $95$, and $175$ for $s=2$ at $N=4,5,6$, and $575$ for $s=3$ at $N=5$. The charge-resolved counts are also invariant under permutations of the color labels, as required by the color-permutation symmetry.

\begin{figure*}[t!]
    \centering
    \includegraphics[width=\linewidth]{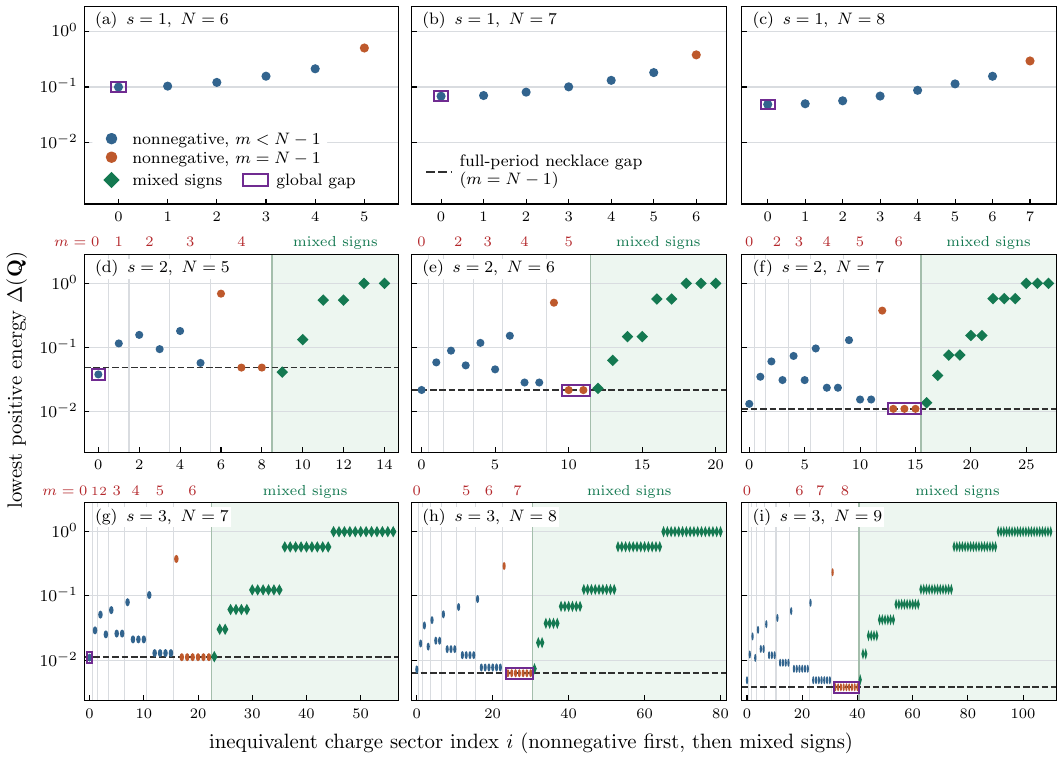}
    \caption{\textbf{Lowest positive energies across charge sectors of the periodic Motzkin chain.} The top, middle, and bottom rows show $s=1,2,3$, respectively. Each point shows the lowest positive eigenvalue in a given charge sector obtained by exact diagonalization; sectors related by color permutations or simultaneous charge reversal are shown only once. Blue and orange circles denote nonnegative charge sectors with $m<N-1$ and $m=N-1$, respectively, where $m=\sum_c Q^{(c)}$. Green diamonds show the lowest eigenvalues in mixed-sign charge sectors, which have no zero-energy states. The dashed line marks the exact full-period necklace gap $1-\cos[2\pi/(N(N-1))]$ for $s\geq2$ (see \cref{eq:one_flat_dispersion}). Purple boxes mark the global gap at each system size.}
    \label{fig:global_gap}
\end{figure*}
\subsection{Spin wave excitations and gap scaling}
\label{sub:excitations}

Color changes which excitations control the smallest gaps. In the uncolored chains, as shown in \cref{fig:global_gap}, the lowest-lying excitation obtained via ED lies in the $m = 0$ (equivalently, the $Q=0$ balanced sector). For \(s=2\) and \(s=3\), the lowest-lying excitation shifts to a mixed-color necklace with one flat step (\(m=N-1\)) at \(N=6\) and \(N=8\), respectively. This necklace remains the lowest-energy excitation at the largest system sizes studied, a trend that may persist for larger systems. These excitations are exact spin waves. Within the one-flat-step manifold, the lowest-energy state occurs for necklaces with maximal period, \(p(\lambda)=N-1\). For \(s\geq2\), its gap is independent of \(s\) and scales as \(2\pi^2/N^{4}\), compared with \(N^{-2}\) for a single-color necklace.

In \cref{fig:global_gap}, we also show the spectra of mixed-sign charge sectors. Although \(\Pi^{\mathrm{cross}}\) forces these sectors to have no zero-energy states, they still contain very low-energy states. Among the mixed-sign sectors, \(\bm Q=(1,-1)\) for \(s=2\) and \(\bm Q=(1,0,-1)\) for \(s=3\) have the lowest positive-energy states for the system sizes studied. Nevertheless, for all sizes considered, these energies lie above the lowest-lying excitation; thus, the mixed-sign sectors never set the global gap.

\begin{figure*}[t!]
    \centering
    \includegraphics[width=\linewidth]{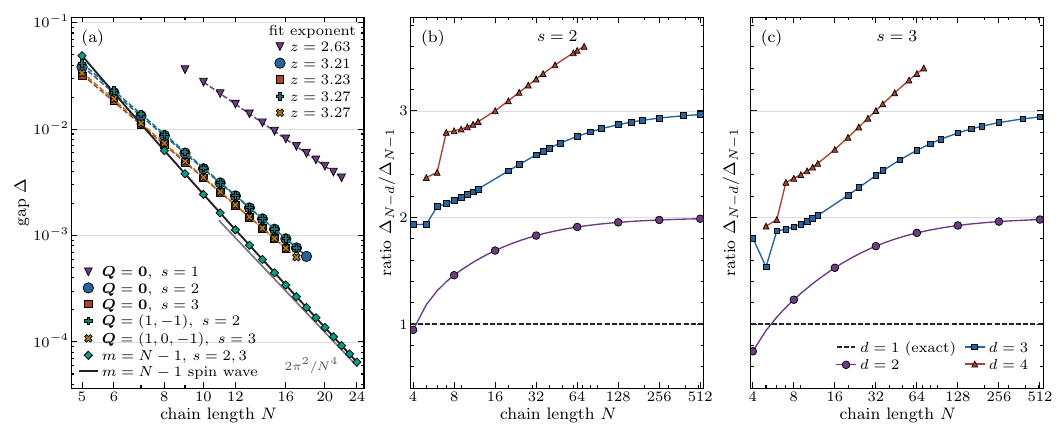}
    \caption{\textbf{Finite-size scaling of excitation gaps in the periodic Motzkin chain.} (a) Lowest positive energies in the balanced sectors $\bm Q=\bm 0$ for $s=1,2,3$ and in the mixed-sign sectors $\bm Q=(1,-1)$ for $s=2$ and $\bm Q=(1,0,-1)$ for $s=3$. Dashed curves are fits to $\Delta\propto N^{-z}$, with exponents given in the upper-right legend. The balanced-sector fits use $N=10$--$24$, $5$--$18$, and $5$--$16$, respectively, and both mixed-sign fits use $N=5$--$17$. Diamonds show the coincident $s=2,3$ gaps for the one-flat-step necklace $[1^{N-2}2]$. The black curve is its exact gap $\Delta_{N-1}=1-\cos[2\pi/(N(N-1))]$, and the gray curve is its large-$N$ form $2\pi^2/N^4$. (b, c) Ratios $\Delta_{N-d}/\Delta_{N-1}$ for $s=2$ and $s=3$, respectively, for $d=2,3,4$ flat steps. The numerator is the lowest positive energy in the block of the $m$ sector necklace $[1^{m-1}2]$, with $m=N-d$. The dashed horizontal line at unity marks the exact $d=1$ excitation.}
    \label{fig:q0_gap_scaling}
\end{figure*}
\subsubsection{Exact spin wave in necklaces with one flat step}

An up-type sector with $m=N-1$ contains exactly $N-1$ up-steps and
one flat step $f$. Let $\lambda$ be the necklace of the $N-1$
unmatched colors and $p(\lambda)$ the number of distinct rotations
of its color sequence. The only active move is $g_U^{(c)}$ in
\cref{eq:gU}, which swaps $f$ with a neighboring
up-step without changing the cyclic color order. The same argument
applies to all-down states with $g_D^{(c)}$.

After $N$ clockwise hops, the flat step returns to its original
site, but the color sequence has rotated by one place. For example,
on a four-site ring with $\lambda=[112]$, successive trips around
the ring give
\begin{equation}
    \ket{fu_1u_1u_2}\longrightarrow
    \ket{f u_1u_2u_1}
    \longrightarrow \ket{fu_2u_1u_1}\longrightarrow \ket{fu_1u_1u_2},
\end{equation}
where each digit denotes an up-step of that color and each arrow
stands for four hops. In general, the full spin configuration repeats
after $p(\lambda)$ trips. The flat step therefore hops around a
cycle of $M=Np(\lambda)$ distinct spin configurations.

Label the configurations $\ket{r;\lambda}$ in the order of clockwise
hops, with $r$ understood modulo $M$. The two bonds next to the flat
step give the tight-binding Hamiltonian
\begin{equation}
    H_{\mathrm{PBC}}\ket{r;\lambda} =
    \ket{r;\lambda}-\frac12\left(
       \ket{r-1;\lambda}+\ket{r+1;\lambda}\right).
       \label{eq:SW_Hamiltonian}
\end{equation}
Fourier waves around this cycle are exact eigenstates,
\begin{align}
    \ket{q;\lambda} &=
    \frac{1}{\sqrt M}\sum_{r=0}^{M-1}
       e^{-2\pi \iota q r/M}\ket{r;\lambda}, \\
    E_q(\lambda) &= 1-\cos\left(\frac{2\pi q}{M}\right),
        \qquad q=0,\ldots,M-1 .
    \label{eq:one_flat_dispersion}
\end{align}
Here $q$ labels the wave along the sequence of spin configurations.
The $q=0$ state is the equal-amplitude necklace ground state. The
first positive level occurs at $q=\pm1$ modulo $M$ with lattice momentum $k = \pm 2\pi/N$. This gap
$1-\cos[2\pi/(Np(\lambda))]$ decreases as the necklace period grows.
The spectrum is independent of $s$ at fixed $N$ and $p(\lambda)$.
The allowed hops have the same matrix elements for every color and
the color sequence enters only through the cycle length $M$.

In a single-color necklace, $p(\lambda)=1$ and the configuration
repeats after $N$ hops. Its gap is $1-\cos(2\pi/N)\sim 2\pi^2/N^2$. This also holds for the $s=1$, $m=N-1$ sector. For $s\geq2$ and $N\geq3$, a mixed-color necklace can reach the longest possible color sequence with $p(\lambda)=N-1$, for instance with the color sequence
$[1^{N-2}2]$. The flat step then makes $N-1$ circuits of the ring
before the configuration repeats. Every necklace of this maximal
period has the same gap, which is the smallest in the $m=N-1$
manifold,
\begin{equation}
    \Delta_{N-1}(N)
    {=}1{-}\cos\left(\frac{2\pi}{N(N{-}1)}\right)
    {\sim} \frac{2\pi^2}{N^4}~{\rm as~}N{\to}\infty.
    \label{eq:one_flat_gap_bound}
\end{equation}
The longer cycle lowers the smallest wavenumber in the configuration basis by a factor of $N-1$. Since the dispersion is quadratic at small wavenumber, mixing colors reduces the gap by an extra factor of order $N^{-2}$. This spin wave construction applies to the all-down sectors as well.

This construction can also be extended to sectors with multiple flat-step necklaces. In these sectors, the local move \(ff \to u^{(c)}d^{(c)}\) becomes active. When the flat steps are far apart, they behave like single-step spin waves. As they approach neighboring sites, however, they create \(u^{(c)}d^{(c)}\) pairs, so the one-flat solution no longer applies directly. 

\subsubsection{Finite-size scaling and the global gap}

In this section, we determine the global gap---the lowest positive eigenvalue over all charge sectors and momenta---of the periodic colored Motzkin chain using ED, and study its finite-size scaling.

\cref{fig:q0_gap_scaling}(a) compares the exact spin-wave gap with the
lowest positive energies obtained by ED in the balanced sector
$\bm Q=\bm 0$. The lowest balanced-sector excitation is a doublet with
one state at each momentum $k=\pm 2\pi/N$ for $s=1$ ($3\leq N\leq 24$),
a single state at $k=0$ for $s=2$ ($3\leq N\leq 12$), and a doublet with
both states at $k=0$ for $s=3$ ($3\leq N\leq 11$). The $m=N-1$ results for the necklace $[1^{N-2}2]$ coincide for $s=2$ and $s=3$ and agree with \cref{eq:one_flat_gap_bound} over the plotted range $N=5$--$24$. Fits of the balanced sector gaps to $\sim 1/N^{z}$ give $z=2.63$ for $s=1$ over $N=10$--$24$, $3.21$ for $s=2$ over $N=5$--$18$, and $3.23$ for $s=3$ over $N=5$--$16$. The uncolored estimate is consistent with the rigorously established bound $z\geq5/2$ of Ref.~\cite{McCarthy25}. For $s=2,3$, the exact spin-wave gap lies below the balanced gap at the larger sizes and falls faster than the fitted balanced-sector power laws. This coexistence of distinct power-law gap scaling across different sectors echoes the multiple dynamics identified in the open chain~\cite{Chen_2017}.

\cref{fig:q0_gap_scaling}(a) also shows the lowest positive energies in the mixed-sign charge sectors $\bm Q=(1,-1)$ for $s=2$ and $\bm Q=(1,0,-1)$ for $s=3$. Power-law fits $\Delta\propto N^{-z}$ over $N=5$--$17$ give $z\approx 3.27$ in both sectors, close to the fitted balanced-sector exponents for $s=2,3$.

We also note that estimating $z$ of the $\bm Q = 0$ gap from small-system ED is strongly affected by finite-size effects: changing the fitting range in $N$ produces a pronounced drift in the estimated value of $z$. To account for this, we empirically test the scaling ansatz $\sim N^{-z}e^{-b/N^2}$, where $c$ is an additional fitting parameter. As $N$ increases, the exponential factor approaches one, and the ansatz reduces to the previously used form, $\sim N^{-z}$. For $s=1$, the ansatz over $N=9-24$ gives $z=2.665(3)$, stable when the lower end of the window is raised from $N=9$ to $16$, and consistent with $8/3$. For $s=2$ and $3$, restricting to $N\geq 9$ for $s=2$ and $N\geq 10$ for $s=3$ gives $z\approx3.23$ and $z\approx3.20-3.25$, which suggests that $z$ is independent of $s$ within our precision.
For the mixed-sign sectors, fitting with this scaling ansatz over $N=5$--$17$ gives $z=3.254$ for $s=2$ and $z=3.281$ for $s=3$. See \cref{tab:z_fits} for a complete list of fitting exponents for various charge sectors.

Further, in \cref{fig:q0_gap_scaling}(b) and (c), we compute the first positive energies of the longest-period necklaces with $d=2,3,$ and $4$ flat steps for $s=2$ and $s=3$, respectively. The label for this sector is $\lambda=[1^{m-1}2]$, where $m=N-d$, and its period is $p(\lambda)=N-d$. When a spin wave contains multiple flat steps, the move
$ff \leftrightarrow u^{(c)}d^{(c)}$ becomes active: neighboring flat steps can annihilate, while steps that are far apart behave approximately as independent one-flat-step spin waves.
We plot the ratio $\Delta_{N-d}/\Delta_{N-1}$, where $\Delta_{N-d}$ is the gap in the corresponding necklace sector. For $d=2,3$, the ratios approach $d$ for large systems, as shown in \cref{fig:q0_gap_scaling}(b) and (c). For $d=4$, the largest system size accessible to our numerics does not yet show convergence to $4$, although the same trend may emerge at larger sizes. This suggests that, at large $N$, exciting a spin wave with $d$ flat steps costs approximately the energy of $d$ independent one-flat-step spin waves, up to finite-size corrections. These $d$-flat-step spin waves also scale as $1/N^4$, with a larger prefactor: for large $N$, $\Delta_{N-d}\approx d \Delta_{N-1} \left(1 + \mathcal O(N^{-1})\right) $. They therefore do not set the global gap since for large $N$, $\Delta_{N-d}\approx d \Delta_{N-1}$.

The sector-resolved spectra in \cref{fig:global_gap} and the scaling comparison in \cref{fig:q0_gap_scaling} suggest that maximal-period necklaces with \(m=N-1\) control the global gap at large \(N\). For every \(s\geq2\), \cref{eq:one_flat_gap_bound} provides an exact upper bound on the global gap.

\begin{table}
    \centering
    \begin{tabular*}{\columnwidth}{@{\extracolsep{\fill}}clllc@{}}
        \toprule
        $s$ & sector & scaling form & $N$ & $z$ \\
        \midrule
        1 & $Q=0$ & $N^{-z}$ & 10--24 & 2.63 \\
        2 & $\bm Q= \bm 0$ & $N^{-z}$ & 10--18 & 3.23 \\
        3 & $\bm Q= \bm 0$ & $N^{-z}$ & 10--16 & 3.24 \\
        2 & $\bm Q=(1,-1)$ & $N^{-z}$ & 10--17 & 3.25 \\
        3 & $\bm Q=(1,0,-1)$ & $N^{-z}$ & 10--17 & 3.26 \\
        \midrule
        1 & $Q=0$ & $N^{-z}e^{-b/N^2}$ & 10--24 & $\approx 2.66\sim8/3$  \\
        2 & $\bm Q=0$ & $N^{-z}e^{-b/N^2}$ & 10--18 & 3.22 \\
        3 & $\bm Q=0$ & $N^{-z}e^{-b/N^2}$ & 10--16 & 3.22 \\
        2 & $\bm Q=(1,-1)$ & $N^{-z}e^{-b/N^2}$ & 10--17 & 3.22 \\
        3 & $\bm Q=(1,0,-1)$ & $N^{-z}e^{-b/N^2}$ & 10--17 & 3.22 \\
        \midrule
        1 & $m=N-1$, $p=1$ & $ 2\pi^2/N^z$ & $N\to\infty$ & 2 \\
        2, 3 & $m=N-1$, $p=N-1$ & $2\pi^2/N^z$ & $N\to\infty$ & 4 \\
        2, 3 & $m=N-d$, $p=N-d$ & $2\pi^2 d/N^z$ & $N\to\infty$ & 4 \\
        \bottomrule
    \end{tabular*}
    \caption{\textbf{Gap exponents $z$ (gap $\sim N^{-z}$) by sector.} The balanced and mixed-sign exponents are obtained from fits to the ED gaps over the listed range of $N$. The fits reach $N_{\max}=24$ for $s=1$, $N_{\max}=17$--$18$ for $s=2$, and $N_{\max}=16$--$17$ for $s=3$, so these values are finite-size estimates. 
    The factor $e^{-b/N^2}$ with $b$ a fitted constant, accounts for finite-size corrections and approaches one as $N$ increases.
    The last two rows give the large-$N$ exponents for
    necklaces with one flat step ($m=N-1$), where $p$ is the necklace
    period. For $s\geq 2$, the maximal-period spin-wave gap is given by
    \cref{eq:one_flat_gap_bound}.}
    \label{tab:z_fits}
\end{table}

\section{Summary and outlook}
\label{sec: Discussion}

We have characterized the zero-energy ground-state space of the periodic $s$-colored Motzkin chain by classifying the connected classes of spin configurations generated by its local moves. Each allowed class supports one equal-amplitude ground state, while a class containing a configuration penalized by a cross-projector contributes nothing. For $1\leq m<N$, the moves remove matched pairs but preserve the cyclic order of the unmatched colors. A remaining flat step allows this sequence to rotate around the ring. These connected classes are therefore labeled by MacMahon necklaces. Together with the balanced state and the all-up and all-down product states, they give the ground state degeneracy counting in \cref{eq: colored_PBC_Motzkin_GSD}. Charge-resolved exact diagonalization agrees with the formula for all the system sizes studied. We have also constructed the normalized ground state of each allowed class and counted its basis configurations.

For $s>1$, the maximally unmatched product states supply the leading contribution to the exponentially (in the chain length) growing ground-state degeneracy. The necklace states provide a structured contribution that is smaller by a factor of order $N$. Consequently, the residual entropy density is $k_{\mathrm B}\ln(s)$ in the thermodynamic limit. 

We also derive exact spin-wave excitations for mixed-color necklaces with one flat step and maximal period. For every $s\geq 2$, the gap in these sectors is independent of $s$ and scales as $2\pi^2/N^4$ at large $N$. Since the spin-wave energy gives an upper bound on the global gap, the latter closes at least as fast as $N^{-4}$. Exact diagonalization confirms this scaling and shows that the spin wave sets the global gap at the largest sizes studied for $s=2$ and $3$. Together, these results strongly suggest that the spin wave sets the global gap for every $s\geq2$ at sufficiently large $N$. Establishing this analytically requires showing that no other sector has a lower positive-energy excitation, but we have not been able to prove this.

The uncolored chains ($s = 1$) behave qualitatively differently from the colored chains in terms of degeneracy, residual entropy, and gap scaling. The ground states have a degeneracy of $2N+1$~\cite{Pronko25_Motzkin} that grows only linearly with $N$, and all of them have zero momentum. For $s>1$, the cyclic order of the colors provides an additional label; thus, the degeneracy grows exponentially, and some of the maximally unmatched states lie in non-zero momentum sectors as well. Consequently, the residual entropy density vanishes in the thermodynamic limit for $s=1$ but has a finite value for $s>1$. The low-energy spectrum differs as well. For $s=1$, the smallest gap for large $N$ lies in the balanced sector, with a dynamical exponent $z \approx 8/3=2.\bar{6}$ ($z \approx 2.62$ for a pure power-law fit), while the one-flat-step spin wave closes more slowly with $z = 2$. For $s>1$, the exact one-flat-step spin-wave gap scales as $N^{-4}$, i.e., has a dynamical exponent of $z = 4$. Exact diagonalization identifies this excitation as the lowest one at the largest sizes for which all charge sectors have been examined (comparisons with selected sectors at larger sizes are also consistent with this identification), suggesting that it controls the asymptotic global gap.

The necklace connection identifies the color information that survives the local dynamics. This viewpoint may help classify ground states of other frustration-free Hamiltonians: identify
their local moves, determine what information those moves preserve, and count the connected classes that satisfy all projector constraints. The periodic colored Fredkin chain is a natural case to examine. The uncolored spin-$1/2$ periodic Fredkin chain has a degeneracy of $N + 1$ for odd $N$ and $N+2$ for even $N$~\cite{salberger16, Pronko25_Fredkin}, and non-local raising and lowering operators have been constructed~\cite{Pronko25_Fredkin}. It remains to be seen what combinatorial structures label the connected classes of the colored Fredkin chain.

The decomposition of the Hilbert space into disconnected sectors of the local-move dynamics, including necklace-labeled sectors and frozen maximally unmatched product states, results in Hilbert-space fragmentation~\cite{Sala20}. Exploring the dynamics and thermalization within these sectors is an interesting direction for future work.

The ground state subspace of the periodic uncolored chain supports an approximate quantum error-correcting code~\cite{Brandao19}. Extending that work to determine whether the large ground-state space of the colored chain also supports such a code is a question worth pursuing. The nonlocal raising and lowering operators for the uncolored periodic Motzkin chain proposed in Ref.~\cite{Pronko25_Motzkin} change its charge while commuting with the Hamiltonian, and are conjectured to generate a symplectic Lie algebra. Constructing analogous operators for colored chains could clarify how their zero-energy sectors are related and whether such operators could serve as logical operations.
   
For studying larger systems, exact neural-network representations of Motzkin states~\cite{Zha26} may help. Exact quantum circuits have recently been constructed for the open colored Motzkin and Fredkin chains~\cite{gaidai26}, and a Rydberg-atom realization of the uncolored chain has also been proposed~\cite{Mukherjee26}. These motivate the exploration of circuit-based and experimental implementations of the colored periodic chains. We leave these and other interesting avenues to explore for the future.

\section*{Data availability}
All the data used in this study are
publicly available via Zenodo at \url{https://doi.org/10.5281/zenodo.25092057}.

\begin{acknowledgments}
    We acknowledge valuable discussions with Anup B. Dixit and Sankaran Viswanath. The work was made possible by financial support from the Anusandhan National Research Foundation (ANRF) of the Department of Science and Technology (DST) via the Mathematical Research Impact Centric Support (MATRICS) Grant No. MTR/2023/000002 and the Advanced Research Grant No. ANRF/ARG/2025/000562/PS and National Postdoctoral Fellowship Grant No. PDF/2025/002176. RK acknowledges the support of the NSF through Grant No. DMR-2531425. ACB is grateful to the Lodha Theoretical Physics Institute (LTPI) for its hospitality, where part of this work was completed. 
    Computational portions of this research work were conducted using the Nandadevi and Kamet supercomputers maintained and supported by the Institute of Mathematical Sciences' High-Performance Computing Center and the HPC facility at IISER Bhopal. The code for the numerics was developed with assistance from AI tools Claude and ChatGPT; it was fully reviewed, tested, and verified by the authors.
\end{acknowledgments}

\bibliography{references}
\end{document}